\pdfoutput=1
\documentclass[journal]{IEEEtran}

\usepackage{graphicx}
\usepackage{booktabs}
\usepackage{multirow}
\usepackage{bbm}
\usepackage{flushend}
\usepackage{url}
\usepackage{cite}
\usepackage{amsmath}
\usepackage{threeparttable}
\usepackage{amssymb}
\usepackage{stfloats}
\usepackage[table,xcdraw]{xcolor}
\usepackage{tcolorbox} 
\usepackage{bm}

\begin{document}

\title{Multiple Instance Learning for Interpretable Frame-Dependent Synthetic Speech Detection}

\author{
    Eros Rosell\'o, Iv\'an L\'opez-Espejo, Antonio M. Peinado, and Angel M. Gomez
\thanks{This work has been submitted to the IEEE for possible publication. Copyright may be transferred without notice, after which this version may no longer be accessible.}
\thanks{This work is part of the project PID2022-138711OB-I00 funded by MICIU/AEI/10.13039/501100011033 and by ERDF/EU, and the FPI grant PREP2022-000363. (Corresponding author: Eros Rosell\'o.)}
\thanks{The authors are with the Department of Signal Theory, Telematics and Communications, University of Granada, 18071 Granada, Spain (e-mails: \{erosrosello,iloes,amp,amgg\}@ugr.es).}
}

\markboth{}{}
\maketitle

\begin{abstract}
Synthetic speech detectors usually collapse the whole utterance into a single score, so the regions that drive their decisions can only be inferred afterward, with post hoc attribution methods.
We propose a detector that is interpretable by construction: its decision is a fixed, parameter-free combination of per-frame probabilities, so the frame scores are the very quantities the decision is made of.
We formulate detection as multiple instance learning, in which a frame is positive when it carries detectable evidence of spoofing, and derive, under explicit assumptions, a single likelihood for bonafide, fully spoofed, and partially spoofed utterances, so that no frame-level annotation is needed.
For the frame scores to reflect the evidence near each frame, we pursue locality with a training protocol that penalizes non-local solutions by building, on the fly, partially spoofed utterances from bonafide and spoofed recordings of the same speaker.
A simple architecture which employs a frozen self-supervised front-end as a feature extractor is used to test the proposed formulation.
Trained on ASVspoof 2019, the model achieves an equal error rate close to that of a baseline with the same front-end, outperforms it on the ASVspoof 2021 hidden subsets, and, when locality is enforced during training, makes decisions that remain reliable at the natural threshold out of domain, without calibration.
Its frame scores are sparse, and, on a verified subset of PartialSpoof never seen in training, 90--98\% of the active frames lie in the spoofed regions, while bonafide frames far from them are almost never misclassified.
\end{abstract}

\begin{IEEEkeywords}
Anti-spoofing, interpretability, multiple instance learning, synthetic speech detection, wav2vec 2.0.
\end{IEEEkeywords}

\IEEEpeerreviewmaketitle

\section{Introduction}
\label{sec:intro}

\IEEEPARstart{R}{ecent} advances in deep generative models have made synthetic speech increasingly difficult to distinguish from human speech~\cite{2024_Gupta, 2025_Chenb}, motivating research on speech deepfake detection (also referred to as voice anti-spoofing), a line of work driven in part by the ASVspoof challenges~\cite{Wu_2015_ASVspoof2015, Todisco_2019_ASVspoof2019, Yamagishi_2021_ASVspoof2021, Wang_2024_ASVspoof5}.

Most detectors treat the task as an opaque, utterance-level binary classification problem.
Typically, an acoustic backbone, often a self-supervised learning (SSL) model such as wav2vec~2.0~\cite{Baevski_2020_W2V, Tak_2022_AutomaticSpeakerVerification}, processes the utterance and produces a frame-level representation, which is then collapsed into a single representation or score, for example through averaging, statistics pooling, or learned attention~\cite{MartinDonas_2024_ExploringSelfsupervised, Rosello_2023_ConformerBasedClassifier}.
This aggregation hides how much each part of the utterance contributes to the decision.
In forensic settings, however, an utterance-level score alone is rarely enough: an analyst needs to know which parts of a recording support the decision, to verify it, to explain it, and to detect when it rests on spurious cues, such as the silence-duration shortcut of ASVspoof~2019~\cite{Mueller_2021_SpeechisSilver}.
Post hoc attribution methods, such as SHAP~\cite{Ge_2022_ExplainingDeepLearning}, Grad-CAM~\cite{liu2024how}, transformer relevancy~\cite{Grinberg_2025_WhatDoesAudio}, or Integrated Gradients~\cite{Stanek2026}, can highlight the regions that appear to drive a decision, but the explained models are not built to be local or to focus their decision on specific regions: their representations mix information from the whole utterance, so a highlighted region may not contain the evidence itself, which may explain why different methods often disagree~\cite{Grinberg_2025_WhatDoesAudio}.
Another approach is to use interpretable-by-design detectors, which build the explanation into the model instead.
This can be done through temporal class activation maps computed with attentive utterance-level features~\cite{Li_2024_InterpretableTemporalClass}, through linear prediction~\cite{Tamiazzo_2026_ExplainableDesignAudio}, or through phoneme-guided cross-attention that factorizes the spoofing posterior over phonetic classes~\cite{Chhibber_2026_Phon_Expl}.

In this work, we build an interpretable-by-design detector, trained to mark the suspicious regions of an utterance, so that its marks rest on evidence found in those regions.
To this end, in our approach the utterance-level decision is a fixed function of per-frame scores, so these scores are not an explanation computed afterward, but the very quantities the decision is made of.
Unlike the maps of previous interpretable-by-design detectors, computed from utterance-level features~\cite{Li_2024_InterpretableTemporalClass} or over phonetic classes~\cite{Chhibber_2026_Phon_Expl}, our scores are interpretable per-frame probability estimates by construction.

Training such a model, however, raises a problem: available databases only label whole utterances or segments, and if every frame of a spoofed utterance or segment simply inherits that label, the optimal frame score is the same one repeated in every frame, which highlights no particular region.
We solve this by modeling detection as a weakly supervised multiple instance learning (MIL)~\cite{1997_Dietterich} problem, in which an utterance is spoofed if at least one of its frames carries evidence of spoofing.
A spoofed utterance is then explained by the frames that carry such evidence rather than by all of them, while every frame of a bonafide utterance is a known negative, so the frame scores mark the specific regions that drive the decision.
No frame-level annotation of spoofing evidence is needed: the utterance labels of standard corpora are enough to train the model.

Moreover, as mentioned above, the frame scores must be local, since a score that depends on the whole utterance may mark a frame for reasons found elsewhere.
To achieve this, we favor locality primarily through our proposed training protocols, which penalize the use of utterance-level information, and also through a strictly position-wise head on a frozen SSL front-end.
In these protocols, we promote locality by building, on the fly, utterances that combine bonafide and spoofed recordings of the same speaker, so that any leakage of utterance-level information is penalized.
Such constructed utterances are not new: they correspond to partial spoofing, a scenario introduced by the HAD~\cite{Yi_2021_HalfTruthPartially} and PartialSpoof~\cite{zhang2023partialspoof} databases and since extended to newer generation methods~\cite{2024_Cai,Zhong_2024_EnhancingPartiallySpoofed,Luong_2025_LlamaPartialSpoofLLMDriven, Zhang_2025_PartialEditIdentifyingPartial}, often on utterances spliced on the fly during training~\cite{Mao_2026_LocalizingSpeechDeepfakes, Pan2026, Ye2026}.
Unlike these works, our constructed utterances are not used to train the model to detect and localize the spoofed segments.
In our case, partially spoofed data are treated as a tool: during training, they make non-local solutions costly, and at test time, they reveal whether the evidence lies where it should.

The key contributions of this work are as follows:
\begin{itemize}
    \item \textbf{Probabilistic MIL formulation for interpretable detection:} we model the utterance-level decision as an interpretable combination of per-frame probabilities, mathematically derived from explicit assumptions, rather than a combination learned by the neural network. From this formulation, we also derive the loss function, which provides a single objective for bonafide, fully spoofed, and partially spoofed utterances.
    \item \textbf{Locality as a condition for interpretability:} we regard locality as a necessary condition for a frame score to reflect the evidence near that frame and, therefore, for the scores to be interpretable. To push the model toward local representations, we propose a training protocol, based on partially spoofed utterances built on the fly, that penalizes non-local solutions.
    \item \textbf{Paired evaluation of where the evidence lies:} we build a subset of PartialSpoof whose segments are traced back to their source recordings, which allows us to score each bonafide frame both within the partially spoofed utterance and within its original recording, so that we can study the leakage of evidence from the spoofed context into the bonafide regions.
    \item \textbf{Empirical analysis:} we show that, with our MIL formulation, a position-wise head on SSL features already places about 90\% of the active frames in the spoofed regions without explicit locality pressure, while maintaining performance comparable to that of a non-interpretable global model. We also show that our proposed training protocol raises this share to about 98\%, while confining the leakage of evidence to the immediate neighborhood of the spoofed regions.
\end{itemize}

The rest of the paper is organized as follows.
Section~\ref{sec:math_motivation} presents our MIL formulation and the resulting training objective.
Section~\ref{sec: Proposed model} describes the architecture and the training protocols.
Section~\ref{sec: Experimental Setup} details the experimental setup, Section~\ref{sec: Results} reports detection and interpretability results, and Section~\ref{sec: Conclusion} concludes the paper.

\section{Proposed Mathematical Formulation}\label{sec:math_motivation}

Our goal is a detector that marks the frames that drive the decision to classify an utterance as spoofed.
The model therefore returns a score per frame, but this score should not be trained to indicate whether the frame is spoofed or bonafide.
Inheriting the utterance label would make every frame of a spoofed utterance spoofed, so such frame scores would carry no information about where the evidence lies.
What the frame scores should reflect instead is whether a frame carries evidence of spoofing, which we formalize as the presence of detectable spoofing artifacts.
This latent variable is never observed: it is the hypothesis under which we model the decision, not the exact target that we aim to detect.

With this definition, the problem becomes a weakly supervised multiple instance learning (MIL) problem.
In MIL~\cite{1997_Dietterich, carbonneau2018multiple}, training examples are bags of instances, and labels are available for the bags but not for the instances.
Under the standard MIL assumption, a bag is negative if all its instances are negative and positive if at least one of them is positive.
In our case, utterances are bags and frames are instances, and the two classes are asymmetric.
A bonafide utterance contains no spoofing artifacts, so all its frames are known to be negative.
A spoofed utterance is expected to contain artifacts somewhere, but not necessarily in every frame: we know that the bag is positive, but not which of its frames are.
Rather than choosing how to pool the frame scores, we derive the pooling directly from a probabilistic MIL model. 
This model fixes how the frame scores combine into the utterance-level decision, keeping both as probabilities, and the likelihood of the utterance labels gives the objective on which the network is trained.

\subsection{Probabilistic Model}
Using this MIL interpretation, we define the following variables for the synthetic speech detection task:
\begin{itemize}
    \item $S$: the utterance to be classified, represented as a sequence of $T_p$ frames.  
    \item $Y\in\{0,1\}$: label indicating whether utterance $S$ is spoofed, i.e., $Y=0$ if the utterance is bonafide and $Y=1$ if it is spoofed.
    \item $A_t\in\{0,1\}$: latent variable that indicates whether frame $t$ contains detectable artifacts.
    \item $X_t$: local representation of $S$ around frame $t$.
\end{itemize}

\hspace*{0.06 cm}

Our formulation relies on the following assumptions: 

\begin{enumerate}[\IEEEsetlabelwidth{(A3)}]
  \renewcommand{\theenumi}{(A\arabic{enumi})}
  \renewcommand{\labelenumi}{\theenumi}
  \item\label{as:A1 MIL} Standard MIL assumption: the utterance is bonafide if and only if none of its frames contains detectable artifacts, i.e., $Y = \max_t A_t$.
  \item\label{as:A2 Locality} Locality: since $X_t$ is extracted from $S$, conditioning on $S$ only adds the rest of the utterance to $X_t$; we assume that this rest carries no additional information about whether frame $t$ contains artifacts, i.e., $P(A_t = 1 \mid S) = P(A_t = 1 \mid X_t)$.
  \item\label{as:A3 A_t ind} $A_1, \dots, A_{T_p}$ are mutually independent given $S$.
\end{enumerate}

These assumptions simplify the problem and lead to an easily interpretable mathematical formulation.
However, in practice, none of these assumptions holds exactly, and their caveats determine both how the model should be built and how its outputs should be read.
\begin{itemize}
    \item On the bonafide side, \ref{as:A1 MIL} requires $A_t$ to denote artifacts that are specific to synthesis or conversion, rather than any acoustic irregularity. Bonafide recordings may contain other, non-synthetic artifacts and, if these are absent from the bonafide training data, the model may learn to treat them as spoofing evidence. On the spoofed side, \ref{as:A1 MIL} treats partially and fully spoofed utterances in the same way, since the label is well defined for both.
    \item \ref{as:A2 Locality} is the main assumption on which most of the interpretability rests. In practice, utterance-level information is known to be valuable for detecting synthetic speech~\cite{Conti_2022_DeepfakeSpeechDetection}. However, \ref{as:A2 Locality} deliberately discards this information, so that we can measure the evidence present locally around frame $t$, $P(A_t = 1 \mid X_t)$. 
    This has a cost: cues that are only observable at the utterance level cannot be captured by the score of any single frame, which may cause some performance degradation. 
    Without \ref{as:A2 Locality}, however, nothing prevents the per-frame outputs from encoding utterance-level information (i.e., information that does not depend only on frame $t$), which could make the approach collapse.
    We study different ways of enforcing locality through the architecture and the training data (Section~\ref{sec: Proposed model}) and evaluate their impact in Section~\ref{sec: Results}.
    \item \ref{as:A3 A_t ind} states that once the utterance is known, knowing whether one frame has artifacts does not provide additional information about whether another frame has them.
    We consider that this is a reasonable approximation for distant or weakly correlated frames, but not for strongly correlated ones, such as neighboring frames that belong to the same phone or share most of their acoustic information. For these, the same piece of evidence may be counted several times.
\end{itemize}

Under these assumptions,
\begin{align}
    P(Y=0|S) &= P\big({\textstyle\bigcap_t} \{ A_t=0\}\mid S\big) = \prod_{t=1}^{T_p} P(A_t=0\mid S) \nonumber \\
    &= \prod_{t=1}^{T_p} \big(1-P(A_t=1\mid X_t)\big). \label{eq: PY0}
\end{align}
This aggregation has the form of the noisy-OR model~\cite{maron1998framework,viola2005milboost}, in which a binary outcome is produced by independent causes.
In our case, the causes are the frames: each one contributes independently, and a single frame with artifacts is enough to make the utterance spoofed.
In deep MIL, the noisy-OR has been used as a pooling function for other tasks~\cite{liao2019leaky}; here, instead, it is not a design choice of the architecture, but a direct consequence of Assumptions~\ref{as:A1 MIL}--\ref{as:A3 A_t ind}.
As we will show, using it makes both the frame scores and the utterance score interpretable probabilities, and the utterance-level decision can be traced back to the frames that produce it.
With this aggregation the network has to estimate, from each local representation $X_t$, the probability $a_t := P(A_t = 1 \mid X_t)$.

\subsection{Training Objective}\label{subsec:training_objective}
Next, we derive the loss as the negative log-likelihood of the utterance labels under Assumptions~\ref{as:A1 MIL}--\ref{as:A3 A_t ind}, so that the training objective is fully consistent with the probabilistic model introduced above and the network is trained to approximate $a_t$. 
Given the frame probability $a_t$, we define the per-frame spoof evidence as
\begin{equation}
    h_t := -\log P(A_t = 0 \mid S) = -\log(1 - a_t) \;\geq\; 0, \label{eq:evidence}
\end{equation}
which is exactly the binary cross-entropy of frame $t$ with respect to the target $A_t = 0$. 

For any set of frames $\mathcal{F}$, we write $H(\mathcal{F}) := \sum_{t \in \mathcal{F}} h_t$, so that, by \ref{as:A3 A_t ind},
\begin{equation}
    P\big(A_t = 0 \;\, \forall t \in \mathcal{F} \mid S\big) = \prod_{t \in \mathcal{F}} (1 - a_t) = e^{-H(\mathcal{F})}. \label{eq:bag_clean}
\end{equation}

Let $\mathcal{T} = \{1, \dots, T_p\}$ denote the set containing all the frames of utterance $S$.
From (\ref{eq: PY0}), $P(Y = 0 \mid S) = e^{-H(\mathcal{T})}$ and $P(Y = 1 \mid S) = 1 - e^{-H(\mathcal{T})}$; therefore, the negative log-likelihood of the label $y\in\{0,1\}$ is
\begin{equation}
    \mathcal{L}(S, y) = (1 - y)\, H(\mathcal{T}) \;-\; y \log\big(1 - e^{-H(\mathcal{T})}\big). \label{eq:loss_utt}
\end{equation}
This expression makes the asymmetry of the MIL assumption explicit.
For a bonafide utterance ($y = 0$), the loss is $H(\mathcal{T}) = \sum_t -\log(1 - a_t)$, i.e., exactly the sum of frame-level binary cross-entropies with target $0$. 
Thus, under \ref{as:A1 MIL} and \ref{as:A3 A_t ind}, the knowledge that every instance of a negative bag is negative is converted into frame-level supervision.
For a spoofed utterance ($y = 1$), the loss does not factorize over frames; it only requires that the frames, jointly, contain enough evidence to explain the label, without forcing any particular frame to look spoofed.

The loss in (\ref{eq:loss_utt}) depends on the frame probabilities only through their sum $H(\mathcal{T})$: any two frame-score sequences with the same total evidence obtain the same loss, wherever that evidence lies.
In particular, a detector that computes an utterance-level decision and spreads it evenly over the frames is as good, under this loss, as one that concentrates the evidence in the frames that carry it. 
Fully spoofed data cannot tell them apart either, since every frame is spoofed and any placement of the evidence is plausible.
Distinguishing between these sequences requires utterances in which some frames are known to be clean while others are spoofed, i.e., partially spoofed utterances with known boundaries (which are used in the proposed training protocols, Section~\ref{subsec:enforcing loc}).

In this case, we partition the set of frames into three disjoint sets:
\begin{itemize}
    \item $\mathcal{B}$: frames belonging to bonafide segments;
    \item $\mathcal{P}$: frames belonging to spoofed segments;
    \item $\mathcal{E}$: frames excluded from the objective, from which the model should not learn.
\end{itemize}
One could use $\mathcal{E}=\emptyset$; however, spoofed frames that are not expected to carry synthesis cues, or that may contain other cues, can be excluded from the loss without being labeled as bonafide.
For example, concatenating segments is known to produce artifacts that do not originate from the synthesis system, and countermeasures trained on partially spoofed data have been shown to prioritize precisely these regions~\cite{liu2024how, Negroni_2024_Analyzingimpactsplicing}.
Letting them enter either $\mathcal{B}$ or $\mathcal{P}$ would reward the model for detecting splices rather than synthesis cues. 
Other spoofed segments that are not expected to contain synthesis artifacts, such as synthetic silence, may also be excluded.
 
If the whole set $\mathcal{P}$ is treated as a single positive bag, the observation to be modeled is that \emph{all bonafide frames are clean, and the spoofed region, as a whole, contains at least one frame with detectable artifacts}.
By Assumption~\ref{as:A3 A_t ind} and (\ref{eq:bag_clean}),
\begin{multline}
    P(A_t = 0 \;\, \forall t \in \mathcal{B},\mbox{ and }\exists\, t \in \mathcal{P} : A_t = 1  \mid S) \\
    = e^{-H(\mathcal{B})}\cdot\big(1 - e^{-H(\mathcal{P})}\big),
\end{multline}
and the corresponding negative log-likelihood is
\begin{equation}
    \mathcal{L}(S) = H(\mathcal{B}) \;-\; \mathbbm{1}[\mathcal{P} \neq \emptyset]\cdot \log\big(1 - e^{-H(\mathcal{P})}\big), \label{eq:loss_general}
\end{equation}
which is our proposed loss function.
In practice, the probabilities $a_t$ are unknown, and the network provides an estimate of each of them.
For a network that produces a logit $u_t$ for each frame $t$ (Section~\ref{subsec:architecture}), we set $\hat{a}_t = \sigma(u_t)$, where $\sigma(\cdot)$ is the sigmoid function, and use it in place of $a_t$ in the loss.
Minimizing the loss therefore trains $\hat{a}_t$ as a maximum-likelihood estimate of $a_t$ under Assumptions~\ref{as:A1 MIL}--\ref{as:A3 A_t ind}.

Additionally, (\ref{eq:loss_general}) covers all types of training data with a single expression.
For bonafide utterances ($\mathcal{B} = \mathcal{T}$, $\mathcal{P} = \emptyset$) and fully spoofed utterances ($\mathcal{B} = \emptyset$, $\mathcal{P} = \mathcal{T}$), it reduces to (\ref{eq:loss_utt}), while for partially spoofed utterances it combines frame-level supervision on $\mathcal{B}$ with bag-level supervision on $\mathcal{P}$.

Three properties follow. 
First, every frame in $\mathcal{B}$ is pushed toward $\hat{a}_t = 0$ with the standard binary cross-entropy gradient.
Second, every frame in $\mathcal{P}$ receives a gradient, not only the most suspicious one as with max pooling, but the gradient is proportional to $\hat{a}_t$, so updates concentrate on frames that already look suspicious. 
Third, once the spoofed region holds enough evidence, no further pressure is applied to any of its frames. 
This creates an asymmetry: increasing a frame score is costly whenever similar content appears in bonafide speech, since every bonafide frame is penalized individually and without bound, whereas the benefit on the spoofed side saturates once the region holds enough evidence.
The network is therefore encouraged to activate only the frames whose content is clearly absent from bonafide speech.
Thus, frames of $\mathcal{P}$ that resemble bonafide speech should not be pushed toward high scores; since their representations are similar to those of bonafide frames, which are pushed toward zero, they would also tend, indirectly, to receive low scores.

The noisy-OR aggregation has known limitations in weakly supervised sequence learning, where it has been reported to yield overly small instance probabilities~\cite{wang2018comparing}: in long bags many small scores can add up to a confident decision without any instance being clearly detected.
We keep the noisy-OR aggregation because it is what gives the frame scores their meaning: other aggregation strategies common in deep MIL, such as max pooling, mean pooling, smooth approximations of the maximum~\cite{wang2019comparison}, attention-based pooling~\cite{ilse2018attention}, and ranking objectives~\cite{sultani2018real}, do not preserve this probabilistic interpretation, and it would be harder to argue that the scores estimate $a_t$.
Whether the evidence concentrates in a few frames or spreads over the utterance is also determined by how the frame scores are computed and by the data they are trained on, the subject of the next section.
As we will show in Section~\ref{sec: Results}, the frame probabilities estimated by our models are sparse and concentrated in the spoofed regions: detected utterances are explained by a few clearly active frames, rather than by many small scores adding up to a confident decision.

\section{Proposed Architecture and Training}\label{sec: Proposed model}

This section describes how the frame scores $\hat{a}_t$ and the frame representations $X_t$ are computed and how the training data are used to enforce Assumption~\ref{as:A2 Locality}. 
Locality can be pursued in two ways: through the architecture, by extracting frame representations with less utterance-level information, or through the training data, by making non-local solutions costly under the training objective.
We combine both.

\subsection{Architecture}\label{subsec:architecture} 
\begin{figure}[t]
    \centering
    \includegraphics[width=\columnwidth]{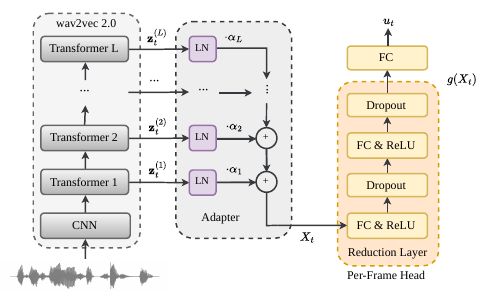}
    \caption{Architecture of the proposed frame scoring system: frozen XLS-R (wav2vec 2.0) front-end; adapter, which extracts the representation $X_t$ of each frame $t$; and reduction layer, applied independently to every frame representation.
    The frame logits $u_t$ are aggregated into the utterance-level decision by the noisy-OR, without learned parameters.
    LN and FC stand for layer normalization and fully connected, respectively.}
    \label{fig:architecture}
\end{figure}

The proposed formulation does not prescribe a specific architecture: any model that maps each frame to a logit $u_t$ without mixing information across frames after the front-end can be trained with (\ref{eq:loss_general}).
We consider that such a model should have three components: an SSL front-end that encodes the waveform, an adapter that integrates the outputs of its layers into one representation $X_t$ per frame, and a position-wise head that maps $X_t$ to $u_t$.
Since our goal is to study the formulation and the training protocols rather than to find the best architecture, we instantiate each component in a minimal form (Fig.~\ref{fig:architecture}), following other SSL-based detectors~\cite{MartinDonas_2024_ExploringSelfsupervised,2026_Rosello}; this isolates the effect of the loss and the training data and leaves room for more powerful choices in the future.

\textbf{Front-end and adapter.}
Any SSL front-end can be used; in this work, the waveform is processed by the frozen 300M-parameter XLS-R model~\cite{Babu_2022_XLSR}, a wav2vec 2.0 model, whose 24 transformer layers provide $L=24$ representations $\mathbf{z}_t^{(l)} \in \mathbb{R}^{1024}$ every 20\,ms, which sets our frame resolution.
The adapter can be any function that combines these layer outputs into one representation per frame, preferably with control over the contribution of each layer, since different layers encode information at different levels, with lower layers staying closer to the acoustic input~\cite{Pasad_2021_LayerWiseAnalysis}.
We use a simple one: a parameter-free layer normalization (LN) of the output of each layer at each frame, followed by a learned weighted sum,
\begin{equation}
    X_t = \sum_{l=1}^{L} \alpha_l \, \mathrm{LN}\big(\mathbf{z}_t^{(l)}\big), \qquad \boldsymbol{\alpha} = \mathrm{softmax}(\mathbf{w}),
\end{equation}
where $\mathbf{w} \in \mathbb{R}^{L}$ is learned.
Utterances are processed whole, zero-padded within the mini-batch, and padded frames are masked.

\textbf{Per-frame head.}
The head can be any function that maps $X_t$ to a logit, as long as it is applied independently to every frame.
We use a reduction layer $g$, made of two fully connected (FC) layers of 256 units, each followed by ReLU and dropout.
It maps the 1024-dimensional $X_t$ to a 256-dimensional embedding, and a linear output unit with weights $\mathbf{v}$ and bias $b$ gives the frame logit:
\begin{equation}
    u_t = \mathbf{v}^\top g(X_t) + b, \quad \hat{a}_t = \sigma(u_t).
\end{equation}
Since the head is applied independently to every frame, $u_t$ depends on frame $t$ only through $X_t$: no pooling, recurrence, or attention after the front-end can propagate information across frames.
All the context that frame $t$ receives comes from the self-attention inside XLS-R, which spans the whole utterance, so \ref{as:A2 Locality} can only hold approximately.
The utterance-level decision is not learned: it is the noisy-OR of the frames (Section~\ref{sec:math_motivation}).

\subsection{Training: How to Enforce Locality}\label{subsec:enforcing loc}

\begin{figure*}[t]
    \centering
    \includegraphics[width=0.80\textwidth]{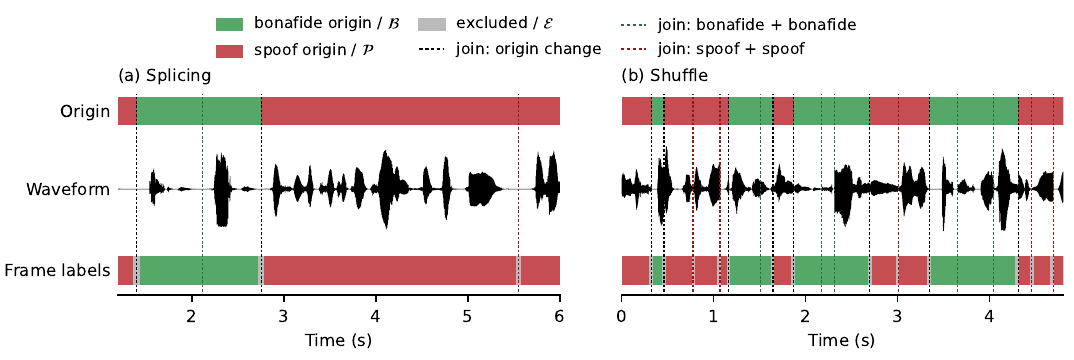}
    \caption{Excerpts (4.8\,s) of constructed training utterances (ASVspoof 2019 training partition, 8--12\,s, same speaker).
    (a) Splicing: whole utterances or chunks between pauses; (b) shuffle: short pieces in random order.
    Bonafide/spoof and spoof/spoof joins get an excluded margin ($\pm$20\,ms, $\pm$10\,ms for \emph{shuffle}), whereas bonafide/bonafide joins remain in $\mathcal{B}$.}
    \label{fig:splicing}
\end{figure*}

The architecture, together with the weighting of the front-end layers, provides the model with the capability to rely on local representations, but not the incentive to do so.
The incentive has to come from the training data.
As shown in Section~\ref{subsec:training_objective}, fully bonafide and fully spoofed utterances may not tell a local solution from a non-local one.
Partially spoofed utterances do, through the term $H(\mathcal{B})$.
Their bonafide frames are known to be clean, so each of them is penalized individually if it receives evidence.
At the same time, through the self-attention of the front-end, their representations also see the spoofed frames of the same utterance.
In the extreme, a model that relies only on utterance-level information would give every frame of a partially spoofed utterance the same score, the clean ones included, and would be penalized for it, whereas a model that relies on local content would not.

We compare three training protocols that apply increasing pressure toward locality, all with the same model and loss: \emph{original}, \emph{splicing}, and \emph{shuffle}.
Comparing them shows whether frame representations are enough to obtain interpretable scores, or whether locality has to be enforced through the training data.

In the \emph{original} protocol, the model is trained on the unmodified utterances of the training set, drawn at random in mini-batches of the same size as in the other protocols: bonafide utterances provide $\mathcal{B}$, and all the frames of a spoofed utterance form $\mathcal{P}$.
The objective then does not penalize non-local solutions, but it does not favor them either.
Every frame whose content also appears in bonafide speech is pushed toward zero evidence, so a position-wise head may still find a local solution if the SSL frame representations are dominated by local content.

The other two protocols build partially spoofed utterances on the fly from the bonafide and spoofed recordings of the training set.
Each constructed utterance concatenates, with a short crossfade at each join, pieces of bonafide and spoofed recordings of the same speaker, so that a change of speaker cannot serve as a cue.
Since the origin of every sample is known, the sets $\mathcal{B}$, $\mathcal{P}$, and $\mathcal{E}$ follow directly (Fig.~\ref{fig:splicing}).
Bonafide pieces, including the joins between two of them, go to $\mathcal{B}$; the union of the spoofed pieces forms the single positive bag $\mathcal{P}$; and a margin around every join that involves a spoofed piece goes to $\mathcal{E}$.
Since the frame scores should reflect synthesis evidence rather than concatenation artifacts, a join by itself must not become evidence.
Mini-batches therefore also contain bonafide-only concatenations, in which the joins are explicitly labeled as clean, and spoof-only concatenations, together with single unmodified utterances of both classes.

\begin{table}[t]
\centering
\caption{Composition of a training mini-batch (32 utterances) for each protocol.
Unmodified: single utterances of the training set.
Long and short pieces: utterances constructed on the fly from long pieces or short pieces (100--400\,ms), taken from bonafide recordings only (Bona.), spoofed recordings only (Spoof), or both (Part., partially spoofed).
}
\label{tab:mini-batches}
\footnotesize
\setlength{\tabcolsep}{3.5pt}
\renewcommand{\arraystretch}{1.15}
\begin{tabular}{l|cc|ccc|cc}
\toprule
 & \multicolumn{2}{c|}{\textbf{Unmodified}} & \multicolumn{3}{c|}{\textbf{Long pieces}} & \multicolumn{2}{c}{\textbf{Short pieces}} \\
\textbf{Protocol} & \textbf{Bona.} & \textbf{Spoof} & \textbf{Bona.} & \textbf{Spoof} & \textbf{Part.} & \textbf{Bona.} & \textbf{Part.} \\
\midrule
\emph{Original} & \multicolumn{2}{c|}{32 (random)} & -- & -- & -- & -- & -- \\
\emph{Splicing} & 2 & 3 & 5 & 2 & 20 & -- & -- \\
\emph{Shuffle}  & 2 & 3 & 3 & 2 & 14 & 2  & 6  \\
\bottomrule
\end{tabular}
\end{table}

In the \emph{splicing} protocol, pieces are whole utterances or chunks between natural pauses, from hundreds of milliseconds to a few seconds (Fig.~\ref{fig:splicing}a).
Long pieces, however, may still allow the model to encode a piece-level decision inside each segment.
The \emph{shuffle} protocol therefore builds a fraction of the mini-batch from short pieces of 100--400\,ms (Fig.~\ref{fig:splicing}b), which increases the number of origin changes per utterance and the pressure toward locality.
As an example, the mini-batch composition of each protocol used in our experiments is given in Table~\ref{tab:mini-batches}.

Orthogonally to the protocol, the synthetic silence inside spoofed recordings (pauses and silences, as detected by a VAD) can either be kept in $\mathcal{P}$, so that it may carry synthesis evidence, or moved to $\mathcal{E}$, so that it cannot be learned as evidence, since silence is a known shortcut of ASVspoof~2019~\cite{Mueller_2021_SpeechisSilver, Rubio_2026_InterventionBasedFramework}.
We evaluate both options, denoted by the suffixes P and E, respectively.

\section{Experimental Setup}\label{sec: Experimental Setup}

In this section, we describe the datasets, the evaluation metrics, the compared systems, and the training details.

\subsection{Datasets}\label{ssec: data}

All models are trained on the ASVspoof~2019 logical access (LA) training partition~\cite{Todisco_2019_ASVspoof2019} 
and validated on its development partition.
In all protocols, leading and trailing silence is trimmed from every utterance, in training and evaluation, to remove the silence-duration shortcut of ASVspoof~2019~\cite{Mueller_2021_SpeechisSilver}.
The kept region spans the speech detected by the Silero voice activity detector (VAD)~\cite{Silero_VAD} plus a 50\,ms margin.

Detection performance is evaluated on the ASVspoof~2019 LA evaluation partition,
and, to assess generalization, on the evaluation subsets of ASVspoof~2021 LA
and deepfake (DF)~\cite{Yamagishi_2021_ASVspoof2021}, and on ASVspoof~5~\cite{Wang_2024_ASVspoof5}.
We also report results on the hidden subsets of ASVspoof~2021~\cite{2022_Liu_ASV21}, in which the organizers removed all silent intervals, as a direct test of the dependence on silence.
In the following, we refer to these databases as ASV19, ASV21, and ASV5.

Section~\ref{ssec: localization} requires partially spoofed utterances whose segments can be traced back to their source recordings, which PartialSpoof~\cite{zhang2023partialspoof} does not provide.
Since PartialSpoof builds its utterances from segments of ASV19 recordings of the same speaker, we locate every segment of at least 100\,ms in the ASV19 evaluation set and keep only the utterances whose segments are all found as exact copies, after discarding those in which the spoofed regions contain only silence.
The resulting verified subset contains 14,299 utterances from 48 speakers and covers all 13 ASV19 evaluation attacks.

\subsection{Evaluation Metrics}\label{ssec: metrics}

The primary detection metric is the pooled equal error rate (EER)~\cite{Bruemmer2013_EER}, standard in synthetic speech detection~\cite{Todisco_2019_ASVspoof2019,Wang_2024_ASVspoof5}.
Nevertheless, since our noisy-OR approach gives an interpretable spoof probability, $P(Y=1 \mid S) = 1 - e^{-H(\mathcal{T})}$, we also report the errors at the natural threshold ($P(Y=1 \mid S) > 0.5$).
For this, we use the half total error rate (HTER), i.e., the average of the false acceptance and false rejection rates~\cite{bengio2004statistical} at the natural threshold. 
All results are averaged over three training runs with different random seeds.

\subsection{Systems and Training Details}\label{ssec: training}

\textbf{Baseline.}
We use SSL-ASP~\cite{MartinDonas_2024_ExploringSelfsupervised} as the baseline, since it uses the same front-end and similar frame-wise layers as our model.
However, it pools all the frames with multi-head attentive pooling, projects the pooled vector to a 128-dimensional embedding, and scores it by its cosine similarity to a learned center, trained with the OC-softmax loss~\cite{Zhang_2021_OCsoftmax} (margins 0.9 and 0.5, scale 20).
These global modules are exactly what \ref{as:A2 Locality} forbids: they make every output depend on the whole utterance.
Our model, which we refer to as SSL-MIL, is SSL-ASP without them, plus a single output unit per frame.
On top of the same frozen XLS-R front-end, it has 328k trainable parameters against 428k for SSL-ASP, the difference being the attentive pooling (67k) and the embedding and center (33k).

\textbf{Training configurations.}
Each of the three protocols of Section~\ref{subsec:enforcing loc} is combined with the two treatments of synthetic silence (P and E), which gives six configurations.
In the \emph{splicing} and \emph{shuffle} protocols, each constructed utterance lasts 8--12\,s and is built from recordings of a single speaker.
In \emph{splicing}, pieces are whole utterances or chunks cut at silent segments, typically 0.7--2.8\,s long (10th--90th percentile).
In \emph{shuffle}, each recording is divided into consecutive pieces, with an initial duration between 100 and 400\,ms; however, to avoid cutting through loud speech, each cut is moved to the lowest-energy point within $\pm$40\,ms of its initial position, even if this point is still within speech.
Pieces from several recordings are then interleaved in random order.

\textbf{Network initialization.}
We initialize the output weights $\mathbf{v}$ from $\mathcal{N}(0, 0.01^2)$ and set the bias so that $\mathrm{softplus}(b) = \log 2 / T_0$, which gives $P(Y=1 \mid S) \approx 0.5$ for an utterance of $T_0$ frames (with $T_0 = 500$, the typical length of the constructed utterances).

\textbf{Training.}
Training data are augmented with RawBoost~\cite{Tak_2022_RawBoost}, combining linear and non-linear convolutive noise with impulsive signal-dependent additive noise; in the \emph{splicing} and \emph{shuffle} protocols, it is applied after each utterance is constructed.
All models are trained with the Adam optimizer~\cite{Kingma2014_ADAM}, an initial learning rate of $3\cdot10^{-4}$, a weight decay of $10^{-4}$, and a mini-batch size of 32.
The learning rate is halved when the validation EER does not improve for four consecutive epochs, early stopping~\cite{1998_Prechelt_BOOK} is applied with a patience of 10 epochs (with a maximum of 200 epochs, never reached), and the model checkpoint from the epoch with the lowest validation EER is retained.
In the \emph{original} protocol (and for SSL-ASP), an epoch is one pass over the training set.
In the \emph{splicing} and \emph{shuffle} protocols, utterances are constructed on the fly, so there is no natural epoch; we define it as 600 constructed mini-batches, a number of updates close to that of an original epoch.
SSL-ASP and the models trained with the \emph{original} protocol are validated on the whole (trimmed) ASV19 development set.
The models trained with \emph{splicing} and \emph{shuffle} are validated on a fixed set of 200 mini-batches, constructed once from the ASV19 development set with the \emph{splicing} recipe.
All models are compared on the same evaluation sets.
All models are trained and evaluated on a single NVIDIA RTX A5000 24\,GB GPU.

\section{Experimental Results} \label{sec: Results}

\begin{table*}[t]
\caption{EER (\%) of the SSL-ASP baseline and SSL-MIL with its different configurations, mean $\pm$ standard deviation over three training runs. Suffixes P and E: synthetic silence in $\mathcal{P}$ or $\mathcal{E}$ (Section~\ref{subsec:enforcing loc}).}
\centering
\label{tab:p1_EER}
\renewcommand{\arraystretch}{1.15}
\begin{tabular}{l|c|cc|cc|c|c}
\toprule
 &  & \multicolumn{2}{c|}{\textbf{ASV21 LA}} & \multicolumn{2}{c|}{\textbf{ASV21 DF}} &  &  \\
\textbf{Model} & \textbf{ASV19 eval} & \textbf{Eval} & \textbf{Hidden} & \textbf{Eval} & \textbf{Hidden} & \textbf{ASV5 eval} & \textbf{Average} \\
\midrule
SSL-ASP & \textbf{2.97 $\pm$ 0.06} & \textbf{8.05 $\pm$ 0.61} & 14.08 $\pm$ 0.97 & \textbf{4.44 $\pm$ 0.80} & 12.12 $\pm$ 1.01 & 10.66 $\pm$ 0.28 & \textbf{8.72} \\
\textit{original} P & 3.81 $\pm$ 0.11 & 8.46 $\pm$ 0.36 & 13.30 $\pm$ 0.93 & 6.48 $\pm$ 0.49 & 10.62 $\pm$ 0.82 & 11.81 $\pm$ 0.11 & 9.08 \\
\textit{original} E & 3.87 $\pm$ 0.16 & 10.42 $\pm$ 0.26 & 13.40 $\pm$ 0.77 & 4.86 $\pm$ 0.69 & 11.13 $\pm$ 1.16 & 12.07 $\pm$ 0.40 & 9.29 \\
\textit{splicing} P & 4.35 $\pm$ 0.11 & 10.71 $\pm$ 0.18 & 13.97 $\pm$ 0.48 & 5.53 $\pm$ 0.07 & 10.96 $\pm$ 0.94 & 11.39 $\pm$ 0.14 & 9.49 \\
\textit{splicing} E & 4.22 $\pm$ 0.23 & 10.83 $\pm$ 0.36 & 13.84 $\pm$ 0.33 & 4.64 $\pm$ 0.43 & 10.25 $\pm$ 0.41 & \textbf{10.48 $\pm$ 0.65} & 9.04 \\
\textit{shuffle} P & 4.46 $\pm$ 0.09 & 9.57 $\pm$ 0.32 & \textbf{12.28 $\pm$ 0.57} & 8.05 $\pm$ 0.67 & 9.34 $\pm$ 0.53 & 14.86 $\pm$ 0.51 & 9.76 \\
\textit{shuffle} E & 4.81 $\pm$ 0.24 & 10.70 $\pm$ 0.42 & 12.31 $\pm$ 0.10 & 5.12 $\pm$ 0.16 & \textbf{8.95 $\pm$ 0.07} & 13.29 $\pm$ 0.52 & 9.20 \\
\bottomrule
\end{tabular}
\end{table*}

\begin{table*}[t]
\centering
\caption{HTER (\%) of SSL-MIL at the natural threshold $P(\text{spoof} \mid S) = 0.5$, reported as mean $\pm$ standard deviation over three training runs. Suffixes P and E denote the treatment of synthetic silence, as in Table~\ref{tab:p1_EER}.}
\label{tab:p1_HTER}
\renewcommand{\arraystretch}{1.15}
\begin{tabular}{l|c|cc|cc|c|c}
\toprule
 &  & \multicolumn{2}{c|}{\textbf{ASV21 LA}} & \multicolumn{2}{c|}{\textbf{ASV21 DF}} &  &  \\
\textbf{Model} & \textbf{ASV19 eval} & \textbf{Eval} & \textbf{Hidden} & \textbf{Eval} & \textbf{Hidden} & \textbf{ASV5 eval} & \textbf{Average} \\
\midrule
\textit{original} P & \textbf{4.16 $\pm$ 0.18} & 12.00 $\pm$ 0.41 & 30.99 $\pm$ 0.78 & 12.12 $\pm$ 1.00 & 24.73 $\pm$ 2.05 & 27.96 $\pm$ 1.00 & 18.66 \\
\textit{original} E & 5.19 $\pm$ 0.55 & 13.70 $\pm$ 0.12 & 28.66 $\pm$ 2.05 & 6.76 $\pm$ 0.66 & 19.41 $\pm$ 3.29 & 27.13 $\pm$ 1.56 & 16.81 \\
\textit{splicing} P & 7.27 $\pm$ 0.44 & 11.32 $\pm$ 0.46 & 21.71 $\pm$ 0.03 & 5.65 $\pm$ 0.21 & 12.37 $\pm$ 0.56 & 17.70 $\pm$ 0.72 & 12.67 \\
\textit{splicing} E & 8.07 $\pm$ 0.71 & 10.91 $\pm$ 0.25 & 18.98 $\pm$ 0.14 & \textbf{4.70 $\pm$ 0.32} & 10.21 $\pm$ 0.52 & 15.74 $\pm$ 0.70 & 11.44 \\
\textit{shuffle} P & 6.52 $\pm$ 0.13 & \textbf{9.54 $\pm$ 0.34} & \textbf{13.11 $\pm$ 0.88} & 8.17 $\pm$ 0.79 & 9.15 $\pm$ 0.83 & 17.57 $\pm$ 0.37 & 10.68 \\
\textit{shuffle} E & 8.42 $\pm$ 0.66 & 10.64 $\pm$ 0.64 & 13.36 $\pm$ 0.98 & 5.31 $\pm$ 0.32 & \textbf{9.04 $\pm$ 0.27} & \textbf{15.24 $\pm$ 1.08} & \textbf{10.33} \\
\bottomrule
\end{tabular}
\end{table*}

This section answers three questions, each building on the previous one.
The first is how SSL-MIL performs compared with SSL-ASP, also at the natural threshold (Section~\ref{ssec: performance}).
The second is whether the frame scores are readable (Section~\ref{ssec: readability}).
The third is whether the evidence lies in the spoofed regions and whether bonafide regions behave as they do within their source recordings, which we study on the verified PartialSpoof subset (Section~\ref{ssec: localization}).
Throughout this section, \textit{shuffle} E is the full proposal, since it combines the strongest locality protocol with the exclusion of synthetic silence; the other configurations serve as ablations of these two choices.

\subsection{Utterance-Level Performance}\label{ssec: performance}

Table~\ref{tab:p1_EER} shows that SSL-MIL remains competitive with the non-interpretable baseline: without its utterance-level modules and with fewer trainable parameters, its best configuration (\textit{splicing} E) obtains an average EER of 9.04\%, against 8.72\% for SSL-ASP.
Results vary across datasets, but one trend is consistent: every SSL-MIL configuration outperforms the baseline on the hidden subsets of ASV21, most clearly with \textit{shuffle} (12.28\% vs.\ 14.08\% on LA and 8.95\% vs.\ 12.12\% on DF).
Since leading and trailing silence is already trimmed in all our data, these subsets differ mainly in that their internal pauses are also removed, so a detector cannot rely on cues outside the speech regions; the improvement suggests that the locality protocols reduce this reliance, and training with joins labeled as clean may also make the models less sensitive to the discontinuities that the removal creates.
The locality protocols have, in turn, a small cost in-domain (from 3.81\% to 4.81\% EER on ASV19 eval), which reappears in the detection rate on PartialSpoof (Section~\ref{ssec: localization}).

The EER measures discrimination at an {\it a posteriori} threshold and therefore says nothing about whether the scores are meaningful by themselves.
Since our goal is interpretability, Table~\ref{tab:p1_HTER} also reports the HTER at the natural threshold $P(\text{spoof} \mid S) = 0.5$: if the scores behave as probabilities, this threshold should be close to optimal, and the HTER close to the EER.

The locality protocols are what make this threshold reliable out of domain.
With \textit{original}, the HTER is close to the EER in-domain (4.16\% vs.\ 3.81\% for \textit{original} P on ASV19 eval), but out of domain the gap widens drastically, reaching 30.99\% on ASV21 LA hidden and 27.96\% on ASV5 eval, more than twice the corresponding EERs.
As locality is enforced more strongly, the average HTER drops from 18.66\% (\textit{original} P) to 10.33\% (\textit{shuffle} E), and on the ASV21 hidden subsets \textit{shuffle} obtains an HTER close to its EER (e.g., 9.04\% vs.\ 8.95\% on DF hidden for \textit{shuffle} E), so the natural threshold remains meaningful under domain shift.
In-domain, the HTER follows the EER and increases with the locality protocols.

The treatment of synthetic silence has a mixed effect on the EER, with $\mathcal{P}$ better on ASV21 LA eval and $\mathcal{E}$ better on ASV21 DF eval, but a consistent one on the HTER: moving it to $\mathcal{E}$ lowers the average HTER for all three protocols.
Preventing the model from learning the silence of spoofed recordings as evidence therefore makes its scores more reliable as probabilities.

Overall, the full proposal, \textit{shuffle} E, which combines the strongest locality protocol with the exclusion of synthetic silence, offers the best balance.
Without any utterance-level back-end, its average EER is within 0.5 points of the SSL-ASP baseline, it clearly outperforms it on the ASV21 hidden subsets (12.31\% vs.\ 14.08\% on LA and 8.95\% vs.\ 12.12\% on DF), and it obtains the lowest average HTER, with scores that remain usable at a natural, probabilistic threshold that the baseline, scored by cosine similarity, does not provide.
The next subsection examines whether these scores are also readable at the frame level.

\subsection{Readable Scores}\label{ssec: readability}

Good utterance-level performance, even at the natural threshold, does not guarantee readable scores.
Our model should highlight the specific frames it holds responsible for the spoofing decision.
A model that assigns a score close to 1 to every frame of a spoofed utterance can make correct utterance-level decisions, but it is no more readable than a global model.
We define a frame as \emph{active} if $\hat{a}_t > 0.5$.
Since $P(\text{spoof} \mid S) \geq \max_t \hat{a}_t$ under the noisy-OR, a single active frame is enough to classify the utterance as spoofed at the natural threshold.
We consider the frame scores readable if active frames are few in detected spoofed utterances and absent from bonafide ones.
We therefore analyze the readability of the SSL-MIL models using their active frames.

\begin{figure}[t]
\centering
\includegraphics[width=0.98\columnwidth]{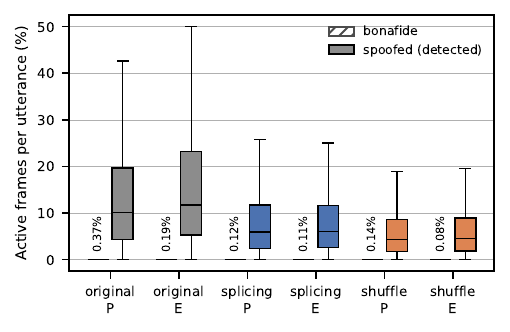}
\caption{Percentage of active frames ($\hat{a}_t > 0.5$) per utterance on ASV19 eval, for utterances detected at the natural threshold. Boxes show the quartiles, and whiskers extend to 1.5 times the interquartile range.  Almost all bonafide utterances have no active frame; thus, the percentage of bonafide utterances with at least one active frame is included above each bonafide box. Results of one training run.}
\label{fig:p2_active}
\end{figure}

Fig.~\ref{fig:p2_active} shows the percentage of active frames per utterance on ASV19 eval.
For all models, almost all bonafide utterances have no active frame (less than 0.37\%).
Among detected spoofed utterances, however, the training protocols differ clearly.
The \textit{original} protocol activates a much larger fraction of frames, whereas \textit{splicing} and \textit{shuffle} activate progressively fewer, delimiting more precisely the regions responsible for the decision.
We attribute this to the locality of the representations: without enforcing locality, neighboring frames share context and may therefore carry the same evidence, whereas enforcing locality confines this information to fewer frames.

\begin{figure}[t]
\centering
\includegraphics[width=0.98\columnwidth]{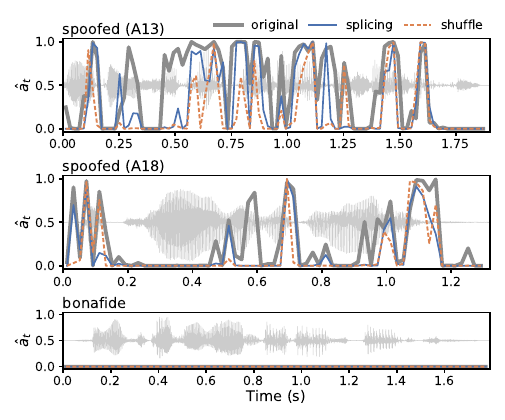}
\caption{Frame scores $\hat{a}_t$ of the \textit{original} E, \textit{splicing} E, and \textit{shuffle} E models (one training run) for two spoofed utterances (attacks A13 and A18) and one bonafide utterance of ASV19 eval, over the waveforms as seen by the models.}
\label{fig:p2_examples}
\end{figure}

Fig.~\ref{fig:p2_examples} illustrates this behavior with three examples.
The model trained with the \textit{original} protocol marks longer stretches of the spoofed utterances, whereas \textit{splicing} and \textit{shuffle} concentrate the evidence in shorter, isolated regions.
These regions are largely shared across the three models, and also across the other training runs (not shown for clarity).
Unlike post hoc attributions, which often disagree on the same utterance~\cite{Grinberg_2025_WhatDoesAudio}, the evidence selected by our models is therefore consistent across training protocols and seeds, and enforcing locality sharpens it rather than relocating it.
This consistency is a prerequisite for relating the marked regions to specific synthesis artifacts, a promising direction for future analysis.
All three models assign $\hat{a}_t \approx 0$ to every frame of the bonafide utterance.

\begin{table}[t]
\centering
\caption{Active frames ($\hat{a}_t > 0.5$) of the E models across databases. Top: median percentage of active frames per spoofed utterance detected at the natural threshold. Bottom: percentage of bonafide utterances with at least one active frame. Values are mean $\pm$ standard deviation over three training runs.}
\label{tab:p2_cross}
\setlength{\tabcolsep}{4pt}
\renewcommand{\arraystretch}{1.15}
\begin{tabular}{l|ccc}
\toprule
\textbf{Database} & \textit{original} E & \textit{splicing} E & \textit{shuffle} E \\
\midrule
\multicolumn{4}{c}{\textit{Active frames per detected spoofed utterance (\%)}} \\
\midrule
ASV19 eval      & 11.4 $\pm$ 0.6 & 5.8 $\pm$ 0.6  & 4.8 $\pm$ 0.3 \\
ASV21 LA eval      & 18.2 $\pm$ 0.8 & 8.6 $\pm$ 0.7  & 6.9 $\pm$ 0.5 \\
ASV21 LA hidden & 24.8 $\pm$ 1.1 & 12.2 $\pm$ 0.8 & 7.9 $\pm$ 0.5 \\
ASV21 DF eval       & 17.4 $\pm$ 0.5 & 8.0 $\pm$ 0.7  & 6.0 $\pm$ 0.3 \\
ASV21 DF hidden & 18.2 $\pm$ 0.7 & 9.3 $\pm$ 0.7  & 6.4 $\pm$ 0.3 \\
ASV5 eval       & 28.0 $\pm$ 0.4 & 7.2 $\pm$ 1.1  & 3.4 $\pm$ 0.3 \\
\midrule
\multicolumn{4}{c}{\textit{Bonafide utterances with an active frame (\%)}} \\
\midrule
ASV19 eval      & 0.27 $\pm$ 0.11 & 0.09 $\pm$ 0.03 & 0.10 $\pm$ 0.02 \\
ASV21 LA eval   & 18.0 $\pm$ 0.7  & 8.9 $\pm$ 0.4  & 8.0 $\pm$ 1.8 \\
ASV21 LA hidden & 50.8 $\pm$ 5.0  & 27.1 $\pm$ 0.5 & 13.5 $\pm$ 2.6 \\
ASV21 DF eval   & 8.8 $\pm$ 1.5   & 2.8 $\pm$ 1.1 & 3.2 $\pm$ 0.6 \\
ASV21 DF hidden & 30.7 $\pm$ 7.6  & 8.7 $\pm$ 0.9  & 5.3 $\pm$ 1.3 \\
ASV5 eval       & 48.6 $\pm$ 1.6  & 25.7 $\pm$ 1.5 & 23.8 $\pm$ 2.1 \\
\bottomrule
\end{tabular}
\end{table}

For the E models, which obtained the lowest average HTER (Table~\ref{tab:p1_HTER}), Table~\ref{tab:p2_cross} reports the median percentage of active frames per detected spoofed utterance on all databases, together with the share of bonafide utterances with an active frame.
The trend observed on ASV19 holds across all databases: the percentage of active frames decreases consistently from \textit{original} to \textit{splicing} and \textit{shuffle}.
Compared with \textit{original}, \textit{shuffle} reduces the share of active frames to less than half in every database, and much further in some of them (e.g., from 28.0\% to 3.4\% on ASV5 eval), while keeping it within a narrow range (3.4--7.9\%).

The bottom part of the table reveals the main source of readability loss out of domain.
Unlike on ASV19, a substantial fraction of bonafide utterances contains at least one active frame, reaching 50.8\% for \textit{original} on ASV21 LA hidden.
Since a single active frame is enough to classify an utterance as spoofed, every bonafide utterance with an active frame is a false alarm at the natural threshold.
These spurious activations therefore explain the high HTER of \textit{original} on ASV21 LA hidden and ASV5 eval (Table~\ref{tab:p1_HTER}).
The locality protocols reduce them by a factor of two to six (e.g., from 30.7\% to 5.3\% on ASV21 DF hidden), although they remain notable on ASV5 eval (23.8\%) and ASV21 LA hidden (13.5\%).
These false alarms do not appear in-domain, where almost no bonafide utterance has an active frame (at most 0.27\%), which suggests that they reflect the limited ability of the frame scorer to generalize to other domains rather than a limitation of the formulation.
The locality protocols already improve this generalization, as the reduction above shows, and frame scorers more powerful than the minimal one used here could improve it further.
Whether the number of active frames separates these false alarms from detected spoofed utterances, which could support a less sensitive decision rule than the noisy-OR, is left for future work.

Overall, the locality protocols not only make the natural threshold more reliable out of domain, but also yield sparse frame scores that point to specific regions of the utterance, which is the main goal of our approach.
\textit{Shuffle} E, the full proposal, gives the sparsest scores, with 3.4--7.9\% of active frames in every database, and the fewest spurious activations in bonafide utterances on most of them.

\subsection{Where the Evidence Lies} \label{ssec: localization}

\begin{table*}[t]
\centering
\caption{Evidence in the spoofed and bonafide regions of the verified PartialSpoof subset. %
Bonafide segments and frames are scored within the partially spoofed utterances (PS) and within their source ASV19 recordings (Src.), where no spoofed speech surrounds them; this reference covers 65\% of the bonafide segments and 82\% of the bonafide frames. 
Distances ($<$100\,ms, $>$500\,ms) are measured to the nearest spoofed region. 
Mean $\pm$ standard deviation over three training runs.}
\label{tab:p3_localization}
\setlength{\tabcolsep}{4pt}
\renewcommand{\arraystretch}{1.15}
\begin{tabular*}{\textwidth}{@{\extracolsep{\fill}}l|c|c|cc|cc|cc}
\toprule
\multirow{3}{*}{\textbf{Model}} & \multirow{3}{*}{\shortstack{\textbf{Detected}\\\textbf{(\%)}}} & \multirow{3}{*}{\shortstack{\textbf{Active frames in}\\\textbf{spoofed regions ($\mathcal{P}$) (\%)}}} & \multicolumn{6}{c}{\textbf{Bonafide regions}} \\
\cmidrule{4-9}
 & & & \multicolumn{2}{c|}{\textbf{Segments as spoof (\%)}} & \multicolumn{2}{c|}{\textbf{Active frames/10k, $<$100\,ms}} & \multicolumn{2}{c}{\textbf{Active frames/10k, $>$500\,ms}} \\
 & & & \textbf{PS} & \textbf{Src.} & \textbf{PS} & \textbf{Src.} & \textbf{PS} & \textbf{Src.} \\
\midrule
\textit{original} P & \textbf{89.4 $\pm$ 0.8} & 90.1 $\pm$ 0.4 & 3.03 $\pm$ 0.31 & 0.08 $\pm$ 0.03 & 40.8 $\pm$ 5.8 & 0.2 $\pm$ 0.1 & 2.6 $\pm$ 0.1 & 0.5 $\pm$ 0.1 \\
\textit{original} E & 86.6 $\pm$ 1.2 & 90.5 $\pm$ 1.6 & 4.29 $\pm$ 1.03 & 0.08 $\pm$ 0.02 & 58.0 $\pm$ 18.0 & 0.3 $\pm$ 0.5 & 3.4 $\pm$ 0.2 & 0.5 $\pm$ 0.2 \\
\textit{splicing} P & 79.0 $\pm$ 2.0 & 96.9 $\pm$ 0.6 & 0.97 $\pm$ 0.38 & 0.07 $\pm$ 0.03 & 9.8 $\pm$ 4.1 & 0.2 $\pm$ 0.3 & 0.5 $\pm$ 0.6 & 0.0 $\pm$ 0.0 \\
\textit{splicing} E & 76.7 $\pm$ 1.5 & 96.8 $\pm$ 0.2 & 0.92 $\pm$ 0.06 & 0.06 $\pm$ 0.02 & 8.5 $\pm$ 0.3 & 0.2 $\pm$ 0.2 & \textbf{0.1 $\pm$ 0.1} & 0.0 $\pm$ 0.0 \\
\textit{shuffle} P & 81.5 $\pm$ 0.3 & 97.7 $\pm$ 0.3 & \textbf{0.46 $\pm$ 0.04} & 0.08 $\pm$ 0.03 & \textbf{3.5 $\pm$ 0.3} & 0.1 $\pm$ 0.1 & 0.2 $\pm$ 0.1 & 0.3 $\pm$ 0.0 \\
\textit{shuffle} E & 76.3 $\pm$ 1.6 & \textbf{97.9 $\pm$ 0.5} & 0.63 $\pm$ 0.17 & 0.03 $\pm$ 0.01 & 5.0 $\pm$ 1.4 & 0.1 $\pm$ 0.2 & 0.3 $\pm$ 0.0 & 0.1 $\pm$ 0.1 \\
\bottomrule
\end{tabular*}
\end{table*}

The previous subsections show that SSL-MIL detects spoofing and produces sparse frame scores, but not whether these scores mark the ``right'' frames.
ASVspoof cannot answer this, since it gives no information about where the evidence of a spoofed utterance lies, and, to the best of our knowledge, no dataset provides the frames that carry such evidence.
We therefore study it indirectly on the verified PartialSpoof subset (Section~\ref{ssec: data}), in which the spoofed and bonafide regions are known, and ask two questions: whether the active frames fall mostly in the spoofed regions and whether the bonafide regions are still treated as bonafide speech.
Table~\ref{tab:p3_localization} gathers the results.

The first column gives the percentage of partially spoofed utterances detected at the natural threshold.
It follows the same trend as ASV19 eval, from which PartialSpoof is built, with \textit{original} detecting 86.6--89.4\% of the utterances and \textit{splicing} and \textit{shuffle} 76.3--81.5\%.
Besides the in-domain cost of the locality protocols observed on ASV19 eval (Section~\ref{ssec: performance}), another possible cause is that sparser evidence makes it more likely that a short spoofed region produces no active frame.
The remaining columns require active frames and are therefore computed on detected utterances only.

The second column answers the first question.
It gives the share of active frames that fall in the spoofed regions, which would be roughly 53.2\% if active frames were placed at random.
For all models it is far higher, and it increases with the locality protocols, from 90.1--90.5\% with \textit{original} to 96.8--97.9\% with \textit{splicing} and \textit{shuffle}.

For the second question, we have a reference.
Each verified bonafide segment is an exact copy of part of an ASV19 bonafide recording, so it can be scored both within the partially spoofed utterance (PS) and within its source recording (Src.), where no spoofed speech surrounds it.
Ideally, both should behave in the same way, and any difference reveals that the spoofed context leaks into the scores of bonafide frames.
We first apply the decision rule of the model to each bonafide segment as if it were an utterance on its own, $1 - e^{-H(\text{segment})} > 0.5$, and report the percentage of segments that would be classified as spoofed.
Within their source recordings, almost no segment is classified as spoofed (at most 0.08\%).
Within the partially spoofed utterances, \textit{original} classifies 3.0--4.3\% of them as spoofed, a clear sign that the spoofed context leaks into the bonafide regions.
The locality protocols reduce this share to about 0.9\% with \textit{splicing} and 0.5--0.6\% with \textit{shuffle}, although it remains above the reference.

The last two groups of columns show where this leakage occurs, through the rate of active bonafide frames per 10,000, for frames close to (less than 100\,ms) and far from (more than 500\,ms) the nearest spoofed region.
Within the source recordings, both rates are close to zero (at most 0.5 per 10,000).
Close to the spoofed regions, the rates are far higher.
With \textit{original}, for instance, 40.8 (P) and 58.0 (E) of every 10,000 bonafide frames within 100\,ms of a spoofed region are active, and the locality protocols reduce this rate by a factor of 4 to 12, down to 3.5--5.0 with \textit{shuffle}.
Far from the spoofed regions, \textit{original} still activates bonafide frames five to seven times more often than in the source recordings, whereas with \textit{splicing} and \textit{shuffle} the rate is comparable to the reference.
In other words, with the locality protocols, the influence of the spoofed context is largely confined to its immediate neighborhood, and distant bonafide frames behave as if no spoofed speech were present.

\section{Conclusions}\label{sec: Conclusion}

In this work, we addressed the interpretability of synthetic speech detectors with a model whose utterance-level decision is, by construction, a fixed function of per-frame scores, so these scores are not a post hoc explanation but the very quantities the decision is made of.
We framed detection as an MIL problem in which a frame is positive when it carries detectable evidence of spoofing, and derived, from a probabilistic model of the decision, a single training objective for bonafide, fully spoofed, and partially spoofed utterances, in which both frame and utterance scores are probabilities.
To make these scores reflect the evidence in each frame, we pursued locality through a position-wise head and a training protocol that places known clean frames in the same context as spoofed ones, without telling the model where the detectable evidence of spoofing lies.

Without any utterance-level back-end, SSL-MIL kept detection performance close to that of a baseline with the same front-end (an average EER of 9.20\% vs.\ 8.72\%) and outperformed it on the hidden subsets of ASV21, where silence cues are not available.
Its decisions can be read at the natural threshold without calibration, and the locality protocols made this threshold reliable out of domain, reducing the average HTER from 18.66\% to 10.33\%.
The frame scores were sparse, and on partially spoofed utterances never seen during training, about 90\% of the active frames fell within the spoofed regions with a position-wise head alone, and up to 97.9\% with the locality protocols, against 53.2\% expected at random.
With these protocols, bonafide frames far enough from the spoofed regions behaved as they do within their source recordings, so the influence of the spoofed context remained confined to its immediate neighborhood.

Future work could strengthen locality at the architectural level, broaden the bonafide training data to reduce spurious activations out of domain, and relate the frame scores to other frame-level information to analyze which cues carry the evidence of each attack.
More broadly, defining the instance label as the presence of evidence, rather than as the class of the instance, may be useful in other weakly supervised detection tasks in which the positive class covers the whole input but its evidence does not.

\bibliographystyle{IEEEtran}
\bibliography{Antispoofing}

\begin{thebibliography}{10}
\providecommand{\url}[1]{#1}
\csname url@samestyle\endcsname
\providecommand{\newblock}{\relax}
\providecommand{\bibinfo}[2]{#2}
\providecommand{\BIBentrySTDinterwordspacing}{\spaceskip=0pt\relax}
\providecommand{\BIBentryALTinterwordstretchfactor}{4}
\providecommand{\BIBentryALTinterwordspacing}{\spaceskip=\fontdimen2\font plus
\BIBentryALTinterwordstretchfactor\fontdimen3\font minus \fontdimen4\font\relax}
\providecommand{\BIBforeignlanguage}[2]{{%
\expandafter\ifx\csname l@#1\endcsname\relax
\typeout{** WARNING: IEEEtran.bst: No hyphenation pattern has been}%
\typeout{** loaded for the language `#1'. Using the pattern for}%
\typeout{** the default language instead.}%
\else
\language=\csname l@#1\endcsname
\fi
#2}}
\providecommand{\BIBdecl}{\relax}
\BIBdecl

\bibitem{2024_Gupta}
P.~Gupta, H.~A. Patil, and R.~C. Guido, ``Vulnerability issues in automatic speaker verification ({ASV}) systems,'' \emph{EURASIP J. Audio, Speech, Music Process.}, vol. 2024, no.~1, 2024, art. no. 10.

\bibitem{2025_Chenb}
S.~Chen, C.~Wang, Y.~Wu, Z.~Zhang, L.~Zhou, S.~Liu, Z.~Chen, Y.~Liu, H.~Wang, J.~Li, L.~He, S.~Zhao, and F.~Wei, ``Neural codec language models are zero-shot text to speech synthesizers,'' \emph{IEEE Trans. Audio, Speech, Lang. Process.}, vol.~33, pp. 705--718, 2025.

\bibitem{Wu_2015_ASVspoof2015}
Z.~Wu, T.~Kinnunen, N.~Evans, J.~Yamagishi, C.~Hanil{\c{c}}i, M.~Sahidullah, and A.~Sizov, ``{ASVspoof} 2015: The first automatic speaker verification spoofing and countermeasures challenge,'' in \emph{Proc. Interspeech}, 2015, pp. 2037--2041.

\bibitem{Todisco_2019_ASVspoof2019}
M.~Todisco, X.~Wang, V.~Vestman, M.~Sahidullah, H.~Delgado, A.~Nautsch, J.~Yamagishi, N.~Evans, T.~H. Kinnunen, and K.~A. Lee, ``{ASVspoof} 2019: Future horizons in spoofed and fake audio detection,'' in \emph{Proc. Interspeech}, 2019, pp. 1008--1012.

\bibitem{Yamagishi_2021_ASVspoof2021}
J.~Yamagishi, X.~Wang, M.~Todisco, M.~Sahidullah, J.~Patino, A.~Nautsch, X.~Liu, K.~A. Lee, T.~Kinnunen, N.~Evans, and H.~Delgado, ``{ASVspoof} 2021: Accelerating progress in spoofed and deepfake speech detection,'' in \emph{Proc. ASVspoof 2021 Workshop}, 2021, pp. 47--54.

\bibitem{Wang_2024_ASVspoof5}
X.~Wang, H.~Delgado, H.~Tak, J.-w. Jung, H.-j. Shim, M.~Todisco, I.~Kukanov, X.~Liu, M.~Sahidullah, T.~H. Kinnunen, N.~Evans, K.~A. Lee, and J.~Yamagishi, ``{ASVspoof} 5: Crowdsourced speech data, deepfakes, and adversarial attacks at scale,'' in \emph{Proc. ASVspoof 2024 Workshop}, 2024, pp. 1--8.

\bibitem{Baevski_2020_W2V}
A.~Baevski, H.~Zhou, A.~Mohamed, and M.~Auli, ``wav2vec 2.0: A framework for self-supervised learning of speech representations,'' in \emph{Proc. Adv. Neural Inf. Process. Syst. (NeurIPS)}, vol.~33, 2020, pp. 12\,449--12\,460.

\bibitem{Tak_2022_AutomaticSpeakerVerification}
H.~Tak, M.~Todisco, X.~Wang, J.-w. Jung, J.~Yamagishi, and N.~Evans, ``Automatic speaker verification spoofing and deepfake detection using wav2vec 2.0 and data augmentation,'' in \emph{Proc. Odyssey: Speaker Lang. Recognit. Workshop}, 2022, pp. 112--119.

\bibitem{MartinDonas_2024_ExploringSelfsupervised}
J.~M. Mart{\'i}n-Do{\~n}as, A.~{\'A}lvarez, E.~Rosell{\'o}, A.~M. Gomez, and A.~M. Peinado, ``Exploring self-supervised embeddings and synthetic data augmentation for robust audio deepfake detection,'' in \emph{Proc. Interspeech}, 2024, pp. 2085--2089.

\bibitem{Rosello_2023_ConformerBasedClassifier}
E.~Rosell{\'o}, A.~Gomez-Alanis, A.~M. Gomez, and A.~M. Peinado, ``A conformer-based classifier for variable-length utterance processing in anti-spoofing,'' in \emph{Proc. Interspeech}, 2023, pp. 5281--5285.

\bibitem{Mueller_2021_SpeechisSilver}
N.~M{\"u}ller, F.~Dieckmann, P.~Czempin, R.~Canals, K.~B{\"o}ttinger, and J.~Williams, ``Speech is silver, silence is golden: What do {ASVspoof}-trained models really learn?'' in \emph{Proc. ASVspoof 2021 Workshop}, 2021, pp. 55--60.

\bibitem{Ge_2022_ExplainingDeepLearning}
W.~Ge, J.~Patino, M.~Todisco, and N.~Evans, ``Explaining deep learning models for spoofing and deepfake detection with {Shapley} additive explanations,'' in \emph{Proc. IEEE Int. Conf. Acoust., Speech, Signal Process. (ICASSP)}, 2022, pp. 6387--6391.

\bibitem{liu2024how}
T.~Liu, L.~Zhang, R.~K. Das, Y.~Ma, R.~Tao, and H.~Li, ``How do neural spoofing countermeasures detect partially spoofed audio?'' in \emph{Proc. Interspeech}, 2024, pp. 1105--1109.

\bibitem{Grinberg_2025_WhatDoesAudio}
P.~Grinberg, A.~Kumar, S.~Koppisetti, and G.~Bharaj, ``What does an audio deepfake detector focus on? {A} study in the time domain,'' in \emph{Proc. IEEE Int. Conf. Acoust., Speech, Signal Process. (ICASSP)}, 2025, pp. 1--5.

\bibitem{Stanek2026}
V.~Stan{\v{e}}k, V.~Jirmusov{\'a}, A.~Firc, K.~Malinka, J.~Re{\v{s}}, and M.~Pere{\v{s}}{\'i}ni, ``What do deepfake speech detectors actually hear?'' in \emph{Proc. Interspeech}, 2026, pp. 5981--5986.

\bibitem{Li_2024_InterpretableTemporalClass}
M.~Li and X.-P. Zhang, ``Interpretable temporal class activation representation for audio spoofing detection,'' in \emph{Proc. Interspeech}, 2024, pp. 1120--1124.

\bibitem{Tamiazzo_2026_ExplainableDesignAudio}
M.~Tamiazzo, S.~Milani, M.~Iuliani, and M.~Fontani, ``Explainable-by-design audio deepfake detection via {Wiener-Hopf} linear prediction,'' in \emph{Proc. ACM Workshop Inf. Hiding Multimedia Secur. (IH\&MMSec)}, 2026, pp. 11--16.

\bibitem{Chhibber_2026_Phon_Expl}
M.~Chhibber, J.~Mishra, and T.~H. Kinnunen, ``Phonetically explainable speech deepfake detection,'' arXiv:2606.15454, 2026.

\bibitem{1997_Dietterich}
T.~G. Dietterich, R.~H. Lathrop, and T.~Lozano-P{\'e}rez, ``Solving the multiple instance problem with axis-parallel rectangles,'' \emph{Artif. Intell.}, vol.~89, no. 1--2, pp. 31--71, 1997.

\bibitem{Yi_2021_HalfTruthPartially}
J.~Yi, Y.~Bai, J.~Tao, H.~Ma, Z.~Tian, C.~Wang, T.~Wang, and R.~Fu, ``Half-truth: A partially fake audio detection dataset,'' in \emph{Proc. Interspeech}, 2021, pp. 1654--1658.

\bibitem{zhang2023partialspoof}
L.~Zhang, X.~Wang, E.~Cooper, N.~Evans, and J.~Yamagishi, ``The {PartialSpoof} database and countermeasures for the detection of short fake speech segments embedded in an utterance,'' \emph{IEEE/ACM Trans. Audio, Speech, Lang. Process.}, vol.~31, pp. 813--825, 2023.

\bibitem{2024_Cai}
Z.~Cai and M.~Li, ``Integrating frame-level boundary detection and deepfake detection for locating manipulated regions in partially spoofed audio forgery attacks,'' \emph{Comput. Speech Lang.}, vol.~85, 2024, art. no. 101597.

\bibitem{Zhong_2024_EnhancingPartiallySpoofed}
J.~Zhong, B.~Li, and J.~Yi, ``Enhancing partially spoofed audio localization with boundary-aware attention mechanism,'' in \emph{Proc. Interspeech}, 2024, pp. 4838--4842.

\bibitem{Luong_2025_LlamaPartialSpoofLLMDriven}
H.-T. Luong, H.~Li, L.~Zhang, K.~A. Lee, and E.~S. Chng, ``{LlamaPartialSpoof}: An {LLM}-driven fake speech dataset simulating disinformation generation,'' in \emph{Proc. IEEE Int. Conf. Acoust., Speech, Signal Process. (ICASSP)}, 2025, pp. 1--5.

\bibitem{Zhang_2025_PartialEditIdentifyingPartial}
Y.~Zhang, B.~Tian, L.~Zhang, and Z.~Duan, ``{PartialEdit}: Identifying partial deepfakes in the era of neural speech editing,'' in \emph{Proc. Interspeech}, 2025, pp. 5353--5357.

\bibitem{Mao_2026_LocalizingSpeechDeepfakes}
Y.~Mao, W.~Huang, and Y.~Qian, ``Localizing speech deepfakes beyond transitions via segment-aware learning,'' in \emph{Proc. IEEE Int. Conf. Acoust., Speech, Signal Process. (ICASSP)}, 2026, pp. 16\,507--16\,511.

\bibitem{Pan2026}
Z.~Pan, H.~Sailor, and J.~Wu, ``Supervised post-training of speech foundation models for robust adaptation in speech deepfake detection,'' in \emph{Proc. Interspeech}, 2026, pp. 6368--6372.

\bibitem{Ye2026}
Z.~Ye, X.~Kang, M.~Huang, K.~Wu, K.~A. Lee, and E.~S. Chng, ``Boundary and intra-segment learning for partial audio deepfake localization,'' arXiv:2609.25822, 2026.

\bibitem{carbonneau2018multiple}
M.-A. Carbonneau, V.~Cheplygina, E.~Granger, and G.~Gagnon, ``Multiple instance learning: A survey of problem characteristics and applications,'' \emph{Pattern Recognit.}, vol.~77, pp. 329--353, 2018.

\bibitem{Conti_2022_DeepfakeSpeechDetection}
E.~Conti, D.~Salvi, C.~Borrelli, B.~Hosler, P.~Bestagini, F.~Antonacci, A.~Sarti, M.~C. Stamm, and S.~Tubaro, ``Deepfake speech detection through emotion recognition: A semantic approach,'' in \emph{Proc. IEEE Int. Conf. Acoust., Speech, Signal Process. (ICASSP)}, 2022, pp. 8962--8966.

\bibitem{maron1998framework}
O.~Maron and T.~Lozano-P{\'e}rez, ``A framework for multiple-instance learning,'' in \emph{Proc. Adv. Neural Inf. Process. Syst. (NIPS)}, vol.~10, 1998, pp. 570--576.

\bibitem{viola2005milboost}
P.~Viola, J.~C. Platt, and C.~Zhang, ``Multiple instance boosting for object detection,'' in \emph{Proc. Adv. Neural Inf. Process. Syst. (NIPS)}, vol.~18, 2005, pp. 1417--1424.

\bibitem{liao2019leaky}
F.~Liao, M.~Liang, Z.~Li, X.~Hu, and S.~Song, ``Evaluate the malignancy of pulmonary nodules using the 3-{D} deep leaky noisy-{OR} network,'' \emph{IEEE Trans. Neural Netw. Learn. Syst.}, vol.~30, no.~11, pp. 3484--3495, 2019.

\bibitem{Negroni_2024_Analyzingimpactsplicing}
V.~Negroni, D.~Salvi, P.~Bestagini, and S.~Tubaro, ``Analyzing the impact of splicing artifacts in partially fake speech signals,'' in \emph{Proc. ASVspoof 2024 Workshop}, 2024, pp. 79--85.

\bibitem{wang2018comparing}
Y.~Wang, J.~Li, and F.~Metze, ``Comparing the max and noisy-{OR} pooling functions in multiple instance learning for weakly supervised sequence learning tasks,'' in \emph{Proc. Interspeech}, 2018, pp. 1339--1343.

\bibitem{wang2019comparison}
------, ``A comparison of five multiple instance learning pooling functions for sound event detection with weak labeling,'' in \emph{Proc. IEEE Int. Conf. Acoust., Speech, Signal Process. (ICASSP)}, 2019, pp. 31--35.

\bibitem{ilse2018attention}
M.~Ilse, J.~M. Tomczak, and M.~Welling, ``Attention-based deep multiple instance learning,'' in \emph{Proc. Int. Conf. Mach. Learn. (ICML)}, 2018, pp. 2127--2136.

\bibitem{sultani2018real}
W.~Sultani, C.~Chen, and M.~Shah, ``Real-world anomaly detection in surveillance videos,'' in \emph{Proc. IEEE/CVF Conf. Comput. Vis. Pattern Recognit. (CVPR)}, 2018, pp. 6479--6488.

\bibitem{2026_Rosello}
E.~Rosell{\'o}, I.~L{\'o}pez-Espejo, A.~M. Peinado, and A.~M. Gomez, ``Dynamic knowledge integration for generalization in synthetic speech detection with relevance-based interpretability,'' \emph{IEEE Trans. Audio, Speech, Lang. Process.}, vol.~34, pp. 4577--4588, 2026.

\bibitem{Babu_2022_XLSR}
A.~Babu, C.~Wang, A.~Tjandra, K.~Lakhotia, Q.~Xu, N.~Goyal, K.~Singh, P.~von Platen, Y.~Saraf, J.~Pino, A.~Baevski, A.~Conneau, and M.~Auli, ``{XLS-R}: Self-supervised cross-lingual speech representation learning at scale,'' in \emph{Proc. Interspeech}, 2022, pp. 2278--2282.

\bibitem{Pasad_2021_LayerWiseAnalysis}
A.~Pasad, J.-C. Chou, and K.~Livescu, ``Layer-wise analysis of a self-supervised speech representation model,'' in \emph{Proc. IEEE Autom. Speech Recognit. Understanding Workshop (ASRU)}, 2021, pp. 914--921.

\bibitem{Rubio_2026_InterventionBasedFramework}
S.~Rubio, P.~Bello, D.~Ribas, A.~Miguel, E.~Lleida, and A.~Ortega, ``An intervention-based framework for shortcut diagnosis in spoofing countermeasures,'' in \emph{Proc. Odyssey: Speaker Lang. Recognit. Workshop}, 2026, pp. 1--8.

\bibitem{Silero_VAD}
{Silero Team}, ``Silero {VAD}: Pre-trained enterprise-grade voice activity detector ({VAD}), number detector and language classifier,'' GitHub repository. [Online]. Available: \url{https://github.com/snakers4/silero-vad}, 2024.

\bibitem{2022_Liu_ASV21}
X.~Liu, X.~Wang, M.~Sahidullah, J.~Patino, H.~Delgado, T.~Kinnunen, M.~Todisco, J.~Yamagishi, N.~Evans, A.~Nautsch, and K.~A. Lee, ``{ASVspoof} 2021: Towards spoofed and deepfake speech detection in the wild,'' \emph{IEEE/ACM Trans. Audio, Speech, Lang. Process.}, vol.~31, pp. 2507--2522, 2023.

\bibitem{Bruemmer2013_EER}
N.~Br{\"u}mmer and E.~de~Villiers, ``The {BOSARIS} toolkit: Theory, algorithms and code for surviving the new {DCF},'' arXiv:1304.2865, 2013.

\bibitem{bengio2004statistical}
S.~Bengio and J.~Mari{\'e}thoz, ``A statistical significance test for person authentication,'' in \emph{Proc. Odyssey: Speaker Lang. Recognit. Workshop}, 2004, pp. 237--244.

\bibitem{Zhang_2021_OCsoftmax}
Y.~Zhang, F.~Jiang, and Z.~Duan, ``One-class learning towards synthetic voice spoofing detection,'' \emph{IEEE Signal Process. Lett.}, vol.~28, pp. 937--941, 2021.

\bibitem{Tak_2022_RawBoost}
H.~Tak, M.~Kamble, J.~Patino, M.~Todisco, and N.~Evans, ``{RawBoost}: A raw data boosting and augmentation method applied to automatic speaker verification anti-spoofing,'' in \emph{Proc. IEEE Int. Conf. Acoust., Speech, Signal Process. (ICASSP)}, 2022, pp. 6382--6386.

\bibitem{Kingma2014_ADAM}
D.~P. Kingma and J.~Ba, ``Adam: A method for stochastic optimization,'' in \emph{Proc. Int. Conf. Learn. Represent. (ICLR)}, 2015.

\bibitem{1998_Prechelt_BOOK}
L.~Prechelt, ``Early stopping -- but when?'' in \emph{Neural Networks: Tricks of the Trade}, ser. Lecture Notes in Computer Science, G.~B. Orr and K.-R. M{\"u}ller, Eds.\hskip 1em plus 0.5em minus 0.4em\relax Berlin, Heidelberg: Springer, 1998, vol. 1524, pp. 55--69.

\end{thebibliography}

\end{document}